\pdfoutput=1

\documentclass[10pt,conference,letterpaper]{IEEEtran}
\usepackage{amsmath,amssymb,booktabs}
\usepackage{graphicx,tabularx}
\usepackage[table]{xcolor}
\definecolor{focusrow}{gray}{0.91}
\newcolumntype{L}{>{\raggedright\arraybackslash}X}
\newcommand{\papertitle}{Partial Sounding for Joint Mode and Beam Selection in Pattern-Reconfigurable MIMO}
\newcommand{\paperauthors}{Shaoyang Sun, Chongwen Huang}
\ifnum\pdfoutput>0
\else
  \AtBeginDvi{\special{ps: [ /Title (\papertitle) /Author (\paperauthors) /DOCINFO pdfmark}}
\fi
\title{\papertitle}
\author{\IEEEauthorblockN{Shaoyang Sun and Chongwen Huang\textsuperscript{*}}
  \IEEEauthorblockA{Zhejiang University, Hangzhou, China\\\textsuperscript{*}Corresponding author: chongwenhuang@zju.edu.cn}}
\begin{document}
\maketitle

\begin{abstract}
In pattern-reconfigurable MIMO, a radiation mode that carried no pilots can support the strongest data beam. We isolate the rate gained by admitting unsounded modes to the beam search while holding the pilot packet, channel estimate and codebook fixed. In simulations with Fourier beams or digital maximum-ratio combining, a learned receiver and a calibrated sparse solver each recover most of the extra mean rate available with perfect channel knowledge. When all modes can carry data, spreading the pilots across them gives the learned receiver a higher mean rate on nominal channels than concentrating the pilots on randomly selected modes. We derive a sounding rule from the calibrated radiation patterns. At each arrival angle we compare the variance of the estimated ray gain with that under balanced sounding, then choose the modes with the smallest worst-case ratio for an isolated ray. With phase-masked Fourier beams, large rate losses relative to the best feasible beam occur predominantly when the sounded patterns point to the same side of broadside. On clustered delay-line profile B under random receiver yaw, the rule selects modes near broadside that give both receivers a higher mean rate than balanced sounding.
\end{abstract}


\section{Introduction}
Changing the radiation pattern of a receive array reweights its propagation paths~\cite{piazza,zheng}. A path almost invisible during sounding can support the strongest data beam in an unsounded mode. Allowing the scheduler to choose that mode gives it a new transmission option. Overestimating the channel can also cause it to discard a stronger beam.

Pattern and channel correlations have long been used to predict untrained modes~\cite{bahceci}. Armandoust \emph{et al.} choose training modes by sector and evaluate the resulting multiuser sum rate~\cite{arm}. Liang \emph{et al.} assign modes to groups of transmit antennas during acquisition~\cite{liang26}. For pixel antennas, Dinis \emph{et al.} choose training patterns by interpolation variance and evaluate the SNR of the selected pattern~\cite{dinis}. Other approaches fit sparse paths to pixel responses~\cite{guo} or vary the probing state over time to identify shared path factors~\cite{trace}. A changing beam codebook likewise motivates reusing past beam measurements~\cite{huangbeam}.

We use matched packets to separate the choice of data modes from the choice of sounding modes. After sounding, we fix the observations, estimate and codebook and change only the modes eligible for data. Before sounding, we keep all modes eligible and redistribute the same 512 observations. A learned receiver based on conditional Gram transport (CGT) and a calibrated sparse solver make their own beam decisions in each test.

Our prior studies placed receive rows at fixed mode counts~\cite{geom} and refined paths for a prescribed sounding pair~\cite{path}. Here we choose which modes receive those rows. Our criterion compares path-gain variance with balanced sounding at each arrival angle. Pairs with equal average sounding energy can differ tenfold in their worst variance penalty.

Table~\ref{tab:offer} shows why an unsounded mode can be worth using even when the receiver would have gained by sounding all four in advance.

\begin{table}[!b]
\centering\caption{Mean rates and paired gains (bit/s/Hz) on 2,000 nominal scenes with eight pilot symbols, 0-dB sounding SNR and 10-dB data SNR. DFT and MRC denote Fourier and maximum-ratio combining. The two-mode layout weights all six pairs equally.}\label{tab:offer}
\small\setlength{\tabcolsep}{2.6pt}\renewcommand{\arraystretch}{1.045}
\begin{tabular*}{\columnwidth}{@{\extracolsep{\fill}}llrrrr@{}}\toprule
 & & \multicolumn{2}{c}{\bfseries Mean rate} & \multicolumn{2}{c}{\bfseries Paired gain}\\
\cmidrule(lr){3-4}\cmidrule(l){5-6}
\textbf{Receiver} & \textbf{Data modes} & \textbf{DFT} & \textbf{MRC} & \textbf{DFT} & \textbf{MRC}\\\midrule
\multicolumn{6}{l}{\emph{Same two-mode packet. Gain over sounded modes only.}}\\
CGT & Sounded & 10.595 & 11.316 & --- & ---\\
CGT & All four & 10.860 & 11.526 & \textbf{0.2653} & \textbf{0.2100}\\
Sparse solver & Sounded & 10.607 & 11.349 & --- & ---\\
Sparse solver & All four & 10.873 & 11.559 & 0.2667 & 0.2098\\
Perfect CSI & Sounded & 10.643 & 11.405 & --- & ---\\
Perfect CSI & All four & 10.949 & 11.656 & 0.3062 & 0.2513\\\midrule
\multicolumn{6}{l}{\emph{Balanced four-mode packet. Gain over two-mode sounding}}\\
\multicolumn{6}{l}{\emph{with all four data modes eligible in both layouts.}}\\
CGT & All four & 10.898 & 11.567 & \textbf{0.0380} & \textbf{0.0417}\\\bottomrule
\end{tabular*}
\end{table}
\begin{figure*}[t]
\centering
\includegraphics[width=\textwidth]{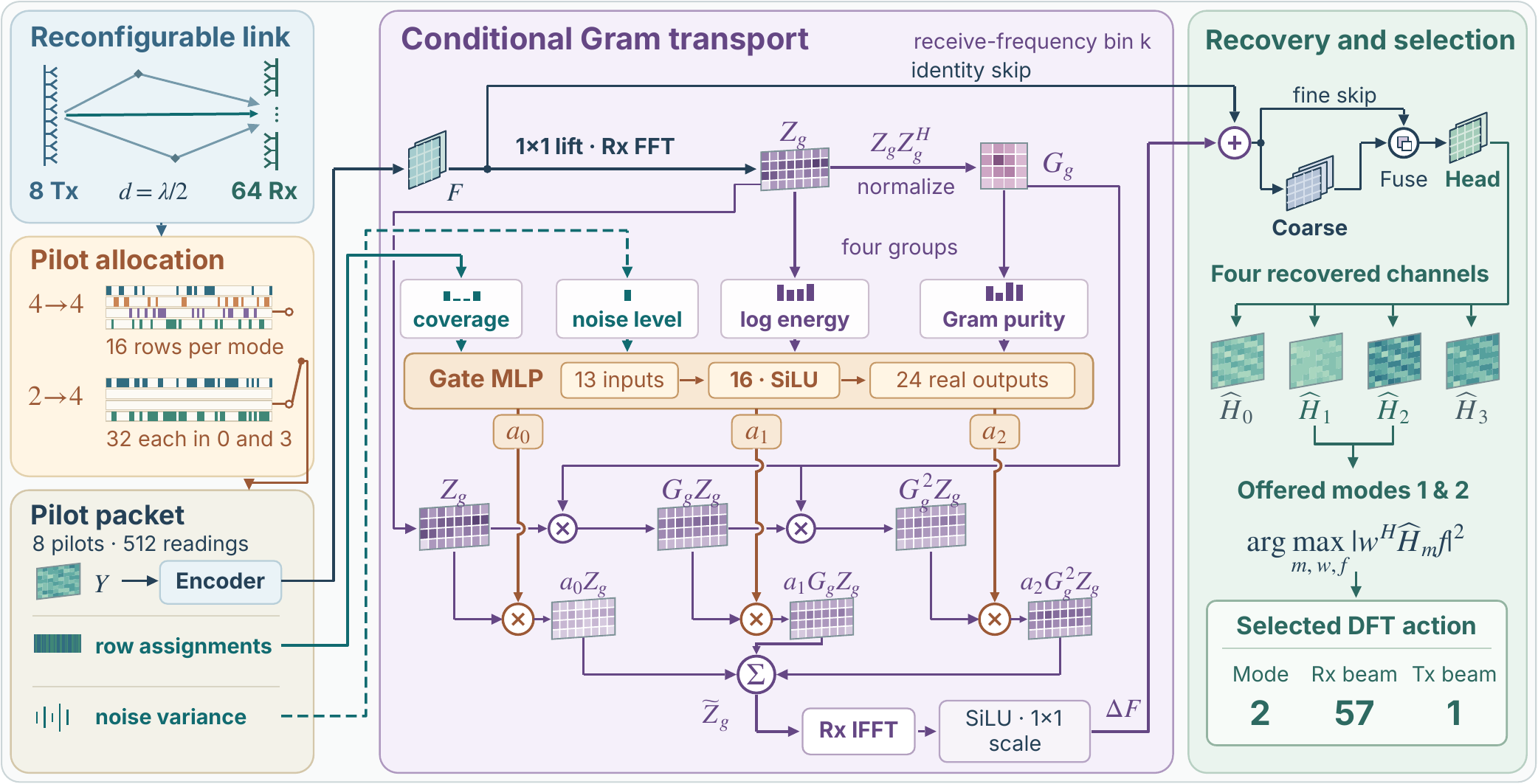}
\caption{CGT reconstructs four mode channels from the same eight-symbol packet. In the example, modes 0 and 3 carry pilots and only modes 1 and 2 may carry data. At 10-dB sounding and data SNR, the receiver selects mode 2, receive beam 57 and transmit beam 1. Changing the eligible modes requires only a new beam search.}
\label{fig:network}
\end{figure*}

\section{Sounding and Data Transmission}\label{sec:system}
\subsection{Array, pilot budget and data modes}
The narrowband link carries a single stream from eight transmit antennas to 64 coherent receive chains. Each receive element keeps its assigned mode during sounding. For data, a single two-bit command selects a common aperture mode and all 64 digital combining weights remain available. Switching time is negligible and element responses are independent of neighboring states. The nominal channel for mode $m\in\mathcal K=\{0,1,2,3\}$ is
\begin{equation}
 H_m=\sum_{\ell=1}^{10}c_\ell p_m(\theta_\ell)
       a_R(\theta_\ell)a_T(\varphi_\ell)^H\in\mathbb C^{64\times8}.
 \label{eq:channel}
\end{equation}
Both arrays are half-wavelength uniform linear arrays with steering entries $[a(\alpha)]_n=e^{\mathrm j\pi n\sin\alpha}$, indexed from zero. The modes share angles and path gains. Their field patterns weight the arriving paths according to
\[
 20\log_{10} p_m(\theta)=8-\min\{12[(\theta-\beta_m)/65^\circ]^2,30\},
\]
where $(\beta_0,\ldots,\beta_3)=(-45,45,-15,15)^\circ$. Arrivals and departures are drawn independently and uniformly on $[-60,60]^\circ$ and $[-90,90]^\circ$, respectively. We draw ten independent standard circular complex Gaussian gains and normalize their joint Euclidean norm to one. The channel remains fixed through data transmission.

Let $X$ be an $8\times8$ unitary pilot matrix. Receive row $i$, set to mode $o_i$, observes $[H_{o_i}]_{i,:}X$ plus noise. Despreading by $X^H$ yields
\begin{equation}
 Y_{it}=[H_{o_i}]_{it}+N_{it},\quad
 N_{it}\overset{\rm iid}{\sim}\mathcal{CN}(0,P_0\,10^{-s/10}).
 \label{eq:observed}
\end{equation}
Here $s$ is the reference sounding signal-to-noise ratio (SNR) in dB and $P_0=3.0041$ is the training mean energy per channel entry across all four modes.

Both layouts in Fig.~\ref{fig:network} measure 512 of 2,048 entries. Balanced sounding ($4{\to}4$) randomly assigns 16 rows to each mode. Two-mode sounding ($2{\to}4$) keeps the rows assigned to the chosen pair $S$ and splits each remaining group equally at random between its two modes, giving each 32 rows. The layouts share 256 measured entries and their noise. Each receiver knows its assignments and noise level.

\subsection{Beam actions and realized rate}
An action $a=(m,w,f)$ specifies a data mode and unit-norm receive and transmit beams. The scheduler may use the sounded pair $S$, its complement $\mathcal U=\mathcal K\setminus S$, or all four modes $\mathcal K$. For balanced sounding, $S$ denotes the pair in the matched two-mode layout. Let $\widehat a_{\mathcal M}$ maximize the predicted rate $R_{\widehat H}$ over the actions $\mathcal A(\mathcal M)$ allowed by eligible set $\mathcal M$. We score the selected action on the true channel using
\begin{align}
 R_H(a)&=\log_2(1+\rho|w^H H_m f|^2),\quad \rho=10/P_0,\nonumber\\
 O(\mathcal M)&=\max_{a\in\mathcal A(\mathcal M)}R_H(a),\nonumber\\
 L(\mathcal M)&=O(\mathcal M)-R_H(\widehat a_{\mathcal M}).
 \label{eq:rate}
\end{align}
The perfect channel state information (CSI) oracle obeys the same beam and mode constraints. Rates are per data symbol at 10-dB reference data SNR. Both layouts leave a payload fraction of $(Q-8)/Q$ in a $Q$-symbol block.

For indexed beam selection~\cite{huangbeam}, native discrete Fourier transform (DFT) codebooks offer 64 receive and eight transmit beams per mode. Phase masks change beam shapes at fixed list size. Digital maximum-ratio combining (MRC) keeps the transmit list and allows any unit receive vector. It maximizes $\|\widehat H_m f\|_2$ over $(m,f)$ and combines along the normalized prediction, assigning zero rate to a null vector. The oracle uses $H_m f$ in both steps, so the loss includes receive misalignment.

\section{Channel Estimates and Beam Selection}\label{sec:cgt}
\subsection{Learned and model-based receivers}
CGT reconstructs all four channels from the observations $Y$, row coordinates, sine and cosine of the mode tag $-\beta_{o_i}$, and noise level (Fig.~\ref{fig:network}). It also denoises the measured entries. The input scale is $1/\sqrt{P_*}$, where $P_*=0.9997065$ is the training mean energy with unit patterns. The reference for SNR remains $P_0$.

The 6.52-million-parameter backbone uses four residual blocks at full resolution (144 channels), four at half resolution (216 channels), then four after upsampling and merging. After the first stage, a pointwise projection splits the features into four groups. At each receive-axis DFT bin, a group forms a matrix $Z\in\mathbb C^{4\times8}$ across four complex streams and eight transmit columns. CGT applies
\begin{align}
 G&=ZZ^H/(\|Z\|_F^2+8\epsilon),\qquad \epsilon=10^{-8},\nonumber\\
 \widetilde Z&=a_0 Z+a_1GZ+a_2G(GZ).
 \label{eq:cgt}
\end{align}
The Gram matrix pools cross-stream correlations over the transmit columns. A singular component with value $d$ is scaled by $a_0+a_1\lambda+a_2\lambda^2$ with $\lambda=d^2/(\|Z\|_F^2+8\epsilon)$~\cite{covnn}. The gate in Fig.~\ref{fig:network} uses group energy, $\mathrm{tr}(G^2)$, mode fractions and noise level. The diagonal control replaces $G$ by $\mathrm{diag}(G)$ in the products and retains the gate. The fixed control learns one coefficient triple per group.

Training minimizes squared error normalized by true channel energy per scene. Minibatches use balanced or two-mode sounding with equal probability, a uniform sounding pair in the latter case, and seven equally likely SNRs from $-10$ to 20~dB. Each of five fits uses 24,000 AdamW updates, batch size 32 and peak step size $6\times10^{-4}$. We reuse 5,000 training and 500 tuning channels from~\cite{path}. Another 500 scenes serve for selection and 2,000 for testing. Full-channel hashes distinguish the test bank from those of~\cite{geom,path}.

The sparse solver fits the calibrated array and pattern responses to $Y$. It searches a $257\times32$ spatial-frequency grid and refines up to 16 paths off-grid. Pursuit stops when the largest squared residual projection per unit atom energy falls to $9\sigma_N^2$ or below, with $\sigma_N^2=P_0\,10^{-s/10}$. The final gain fit uses ridge parameter $30\sigma_N^2$. The columnwise and joint linear minimum mean-square error (LMMSE) baselines use empirical training covariances.

\subsection{How channel error affects a beam decision}
A phase rotation common to an entire mode preserves all its beam powers. For unit beams the amplitude error is therefore bounded by $e=\max_{m\in\mathcal M}\min_\phi\|\widehat H_m-e^{\mathrm j\phi}H_m\|_2$, with the spectral norm. The largest slope of $\log_2(1+\rho x^2)$ on $x\ge0$ is $\sqrt{\rho}/\ln 2$. Bounding the rate error at the true and predicted maximizers gives
\begin{equation}
 L(\mathcal M)\le 2\sup_{a\in\mathcal A(\mathcal M)}|R_H(a)-R_{\widehat H}(a)|
 \le 2\sqrt{\rho}\,e/\ln 2 .
 \label{eq:bound}
\end{equation}
Here $2\sqrt{\rho}/\ln 2=5.26$, so $e\le\ln 2/\sqrt{\rho}$ rules out a loss above 2~bit/s/Hz for both DFT and MRC. On a finite beam list, a gap larger than~\eqref{eq:bound} between the best two true rates preserves the winner.

\section{Rate from Unsounded Modes}\label{sec:results}
\subsection{Reconstruction error and beam ranking}
\begin{table}[t]
\centering\caption{Reconstruction and native-DFT scheduling, averaged over seven sounding SNRs. NMSE scores the missing entries specified in the text. Rate (bit/s/Hz) and exact matches use only the unsounded data modes $\mathcal U$ after two-mode sounding.}\label{tab:recovery}
\small
\setlength{\tabcolsep}{3pt}\renewcommand{\arraystretch}{1.055}
\begin{tabularx}{\columnwidth}{Lrrrr}
\toprule
&\multicolumn{2}{c}{\bfseries Linear NMSE}&\multicolumn{2}{c}{$2{\to}4$, data on $\mathcal U$}\\
\cmidrule(lr){2-3}\cmidrule(l){4-5}
\textbf{Receiver} & $4{\to}4$ & $2{\to}4$ & \textbf{Rate} & \textbf{Match (\%)}\\
\midrule
Columnwise LMMSE & 0.3917 & 0.4312 & 10.181 & 67.34\\
Joint empirical LMMSE & 0.3840 & 0.4250 & 9.796 & 60.90\\
Adapted PR-Net & 0.3775 & 0.4309 & 9.857 & 58.91\\
Adapted ADEN & 0.3612 & 0.4162 & 9.938 & 59.00\\
Multiscale backbone & 0.2161 & 0.2634 & 10.265 & 72.22\\
Diagonal mixing & 0.1456 & 0.1959 & 10.374 & 75.61\\
Fixed coefficients & 0.1425 & 0.1933 & 10.377 & 75.45\\
\rowcolor{focusrow} \textbf{CGT} & \textbf{0.1408} & \textbf{0.1906} & \textbf{10.382} & \textbf{76.00}\\
Oracle & --- & --- & 10.643 & 100.00\\
\bottomrule\end{tabularx}
\end{table}
\begin{figure}[t]
\centering\includegraphics[width=\columnwidth]{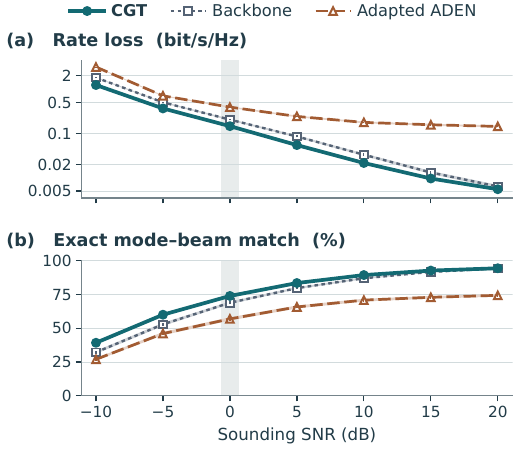}
\caption{Native Fourier codebooks, with data restricted to the two unsounded modes and data SNR fixed at 10~dB. (a) Mean rate loss relative to the oracle on those modes. (b) Frequency of matching its mode and both beam indices. Shading shows pointwise 95\% intervals from 9,999 scene resamples. The vertical band marks 0-dB sounding.}
\label{fig:snr}
\end{figure}
The normalized mean-square errors (NMSEs) in Table~\ref{tab:recovery} use true energy on the scored entries. They cover 1,536 missing entries for balanced sounding and the 1,024 entries of $\mathcal U$ for two-mode sounding. On the same 768 entries of $\mathcal U$ missing under both layouts, CGT's NMSE rises from 0.1430 to 0.1906. The paired increase is 0.0476 (95\% interval $[0.0467,0.0485]$ with fits fixed). It reaches about 0.117 for either same-side pair and changes sign for the inner pair $\{2,3\}$ ($-0.0012$).

Columnwise LMMSE has higher unsounded NMSE than ADEN yet matches the oracle more often (67.34\% versus 59.00\%). Adapted PR-Net~\cite{pr} and ADEN~\cite{aden} operate columnwise. CGT's 9,849-parameter branch reduces backbone NMSE on $\mathcal U$ by 27.6\% and raises exact matches by 3.78 percentage points. Diagonal mixing accounts for 92.7\% of the NMSE reduction. Full mixing lowers NMSE by another 0.00532 ($[0.00518,0.00545]$), adding 0.0022~bit/s/Hz with DFT and 0.0006 with MRC to the gain from admitting unsounded modes at 0~dB. Figure~\ref{fig:snr} shows the DFT results across sounding SNRs.

\subsection{The value of admitting unsounded modes}

For each of the 2,000 nominal scenes, we test every sounding pair with two independent noise draws. We estimate the channel once per packet and search the same codebook over $S$ and over $\mathcal K$. Admitting the unsounded modes changes the realized rate by
\begin{align}
 \Delta_{\rm open}
 &= R_H(\widehat a_{\mathcal K})-R_H(\widehat a_S)\nonumber\\
 &= \underbrace{O(\mathcal K)-O(S)}_{\text{oracle opportunity}}
   -\underbrace{[L(\mathcal K)-L(S)]}_{\text{change in selection loss}}.
 \label{eq:open}
\end{align}
The first term is the extra rate available with perfect CSI. The realized rate falls if expanding the search increases selection loss by more than it increases the oracle rate.

CGT recovers 86.7\% of the mean oracle gain with DFT and 83.6\% with MRC (Table~\ref{tab:offer}). Relative to the sounded-only rates, the increases are 2.50\% and 1.86\%. A bootstrap over whole scenes retains all pairs, noise draws and fits. From 9,999 resamples, the 95\% intervals for the absolute gains are $[0.258,0.273]$ and $[0.204,0.217]$~bit/s/Hz. With DFT, 46.2\% of decisions switch to an unsounded mode. Opening the search raises rate in 42.0\% of all decisions and lowers it in 4.3\%.

The sparse solver has higher all-mode rates than CGT by 0.0129~bit/s/Hz for DFT and 0.0336 for MRC. Their gains from admitting unsounded modes differ by less than 0.0015~bit/s/Hz (paired intervals for sparse minus CGT, $[-0.0017,0.0043]$ and $[-0.0023,0.0019]$). On 4,000 packets with $S=\{0,3\}$, the path refiner of~\cite{path} with ten-path variable-projection initialization gains 0.2258 (DFT) and 0.1646 (MRC), versus 0.2226 and 0.1644 for CGT. The experimental appendix gives the results for each pair.

A pair with more to gain from an expanded search can still deliver a lower final rate. With DFT, CGT gains more on $\{0,2\}$ than on $\{2,3\}$ (0.3003 versus 0.2781~bit/s/Hz) but finishes lower (10.803 versus 10.896). With all modes eligible for both layouts, balanced sounding beats a random pair for CGT (Table~\ref{tab:offer}). The paired 95\% intervals for the gains are $[0.034,0.043]$ for DFT and $[0.038,0.045]$~bit/s/Hz for MRC.

\subsection{Effect of phase-center error}
A phase-center displacement changes each ray's phase according to its arrival angle. It survives the common phase alignment in~\eqref{eq:bound}. In 512 additional scenes we displace each mode by $k_m\lambda/6$ with $k=(-1,1,1,-1)$, multiplying the field by $\exp[\mathrm j k_m(\pi/3)\sin\theta]$ without changing its power. The nominal and displaced cases share rays, layouts, noise, mode descriptions and frozen CGT weights.

With MRC, the oracle gain is almost unchanged (0.2483 versus 0.2482~bit/s/Hz). CGT's mean gain nevertheless falls by 46\%, from 0.2131 to 0.1155. The extra selection loss incurred by opening the search rises from 0.0351 to 0.1327~bit/s/Hz, accounting for the paired drop of 0.0977 ($[0.0843,0.1120]$). With DFT, the oracle gain stays at 0.3145 to four decimals while CGT's gain falls from 0.2748 to 0.2276.

\section{Choosing a Sounding Pair at Fixed Pilot Cost}\label{sec:layout}
\subsection{A worst-angle criterion for pilot allocation}
Consider a single ray with known angles and unknown gain $c$. Its gain-estimation variance depends on the observed path energy~\cite{path}. To choose a layout, we compare this variance with balanced sounding at the same angle. Let $A_J(\theta)=\sum_{m\in J}|p_m(\theta)|^2$ and $B_S=A_S/A_{\mathcal U}$. The least-squares variance is $\sigma_N^2$ divided by the squared norm of the sampled ray atom. This squared norm is $32\cdot8A_S$ for two-mode sounding and $16\cdot8(A_S+A_{\mathcal U})$ for balanced sounding, giving
\begin{equation}
 \frac{\mathrm{var}_{S}(\widehat c)}{\mathrm{var}_{4}(\widehat c)}
 =\frac{A_S+A_{\mathcal U}}{2 A_S}
 =\tfrac12(1+B_S^{-1}).
 \label{eq:coverage}
\end{equation}
The total mean-square error on any common set of target modes $J$ equals $64\cdot8 A_J\,\mathrm{var}(\widehat c)$, so the same ratio applies to reconstructing $\mathcal U$ or $\mathcal K$. Minimizing its worst value on the arrival sector $\Theta$ gives the pattern-only rule
\begin{equation}
 S^\star\in\underset{S\subset\mathcal K,\,|S|=2}{\arg\max}\;
          \min_{\theta\in\Theta} B_S(\theta).
 \label{eq:pair}
\end{equation}

\begin{table}[t]
\centering\caption{Pair selection on $[-60^\circ,60^\circ]$. $\min A_S$ is the weakest absolute sounding power. $\min B_S$ compares sounded to unsounded power. $V_S$ is the maximum variance ratio in~\eqref{eq:coverage}.}\label{tab:geometry}
\small\setlength{\tabcolsep}{3pt}\renewcommand{\arraystretch}{1.055}
\begin{tabularx}{\columnwidth}{Lcrrr}
\toprule
\textbf{Boresights} & \textbf{Pair(s)} & $\min A_S$ & $\min B_S$ (dB) & $V_S$\\
\midrule
Both outer & $\{0,1\}$ & 3.356 & $-5.11$ & 2.12\\
Same side & $\{0,2\},\{1,3\}$ & 0.166 & $-16.34$ & 22.00\\
Mixed, opposite & $\{0,3\},\{1,2\}$ & 1.685 & $-5.22$ & 2.16\\
\rowcolor{focusrow}Both inner & $\{2,3\}$ & 1.838 & $-4.72$ & \textbf{1.98}\\ 
\bottomrule
\end{tabularx}
\end{table}
On 24,000 angular midpoints and both sector endpoints, the outer pair maximizes the weakest absolute power $\min_\theta A_S$. The inner pair minimizes the worst relative variance (Table~\ref{tab:geometry}). On the native beam lists, their mean all-mode rates (inner versus outer) are 10.896 versus 10.884~bit/s/Hz for CGT with DFT and 11.574 versus 11.544 with MRC. The mixed pairs $\{0,2\}$ and $\{0,3\}$ have equal sector-mean power (6.017). Moving one boresight across broadside nevertheless cuts the worst variance ratio from 22.00 to 2.16.

For a single ray with known angles, every candidate beam power contains the common factor $|c|^2$. Replacing a nonzero $c$ by a nonzero estimate $\widehat c$ scales all powers by $|\widehat c/c|^2$. The DFT ranking is preserved, and the MRC direction changes by at most a common phase. Gain uncertainty by itself therefore causes no selection loss in this case. With multiple rays, an error in their relative gains or phases changes the coherent sum differently for different beams.
 
For known-angle multipath, let $D_j$ contain the sampled ray atoms in~\eqref{eq:channel} for layout $j\in\{S,4\}$. At full column rank the gain-error covariance is $\sigma_N^2G_j^{-1}$, where $G_j=D_j^HD_j$. The largest variance ratio over gain contrasts $b^Hc$ is
\begin{equation}
 \Gamma_S=\max_{b\ne0}\frac{b^HG_S^{-1}b}{b^HG_4^{-1}b}
 =\frac{1}{\lambda_{\min}(G_4^{-1/2}G_SG_4^{-1/2})}.
 \label{eq:multi}
\end{equation}
For one ray,~\eqref{eq:multi} reduces to~\eqref{eq:coverage}. With several rays, the cross terms depend on their separation and the sampled rows. We evaluate $\Gamma_S$ at the true angles after sounding. Choosing $S$ in~\eqref{eq:pair} requires only the sector and calibrated patterns.

\subsection{Angular coverage and severe rate losses}
\begin{table}[t]\centering\caption{All-mode scheduling on 1,024 nominal scenes with 48 masked DFT codebooks. Rate is in bit/s/Hz. Risk is the frequency (\%) of $L>2$~bit/s/Hz. A uniform policy weights all its constituent pairs equally.}\label{tab:new}
\small\setlength{\tabcolsep}{3pt}\renewcommand{\arraystretch}{1.055}
\begin{tabularx}{\columnwidth}{Lrrrr}\toprule
&\multicolumn{2}{c}{\bfseries CGT}&\multicolumn{2}{c}{\bfseries Sparse solver}\\
\cmidrule(lr){2-3}\cmidrule(l){4-5}
\textbf{Sounding} & \textbf{Rate} & \textbf{Risk (\%)} & \textbf{Rate} & \textbf{Risk (\%)}\\\midrule
Uniform pair & 9.0611 & 0.2706 & 9.0980 & 0.2043\\
Cross-side pairs & 9.0945 & 0.0175 & 9.1346 & 0.0163\\
\rowcolor{focusrow} \textbf{Coverage pair} $\{2,3\}$ & 9.1015 & 0.0146 & 9.1338 & \textbf{0.0142}\\
Balanced four & \textbf{9.1022} & \textbf{0.0061} & \textbf{9.1398} & 0.0315\\\bottomrule
\end{tabularx}\end{table}
We use two noise draws per scene at 0-dB sounding and 10-dB data SNR. At element $n$ the mask rotates each DFT beam by the phase $u[a\cos(2\pi x_n)+b\cos(6\pi x_n)]$, where $x_n=[n-(N-1)/2]/N$. Each aperture independently draws equiprobable $u=\pm1$, $a\sim\mathrm{Unif}[0.95,1.75]$ and $b\sim\mathrm{Unif}[-0.8,0.8]$. Sixteen mask pairs and three fractional aperture shifts (0, $1/4$, $1/8$) yield 48 codebooks. The layouts share an all-mode oracle averaging 9.1914~bit/s/Hz.

Two of the six pairs put both boresights on the same side of broadside. They account for 7,635 of the 7,979 severe CGT decisions and 1,141 of 1,205 for the solver. Excluding those pairs accounts for 98.9\% of CGT's observed risk reduction from uniform selection to the inner pair (Table~\ref{tab:new}). Within the cross-side group, fixing the inner pair changes rate by 0.0071~bit/s/Hz for CGT ($[0.0038,0.0103]$) and $-0.0008$ for the solver ($[-0.0037,0.0022]$) relative to uniform sampling. Both intervals for the corresponding risk differences include zero.

Balanced sounding gains 0.0007~bit/s/Hz over the inner pair for CGT ($[-0.0038,0.0052]$) and 0.0060 for the solver ($[0.0009,0.0106]$). For CGT, severe events occur in 24 of the 1,024 scenes with the inner pair and in 10 with balanced sounding. The solver gives six and five such scenes, respectively. One scene contributes 25 of its 31 severe balanced-layout decisions. We resample scenes and mask families independently while retaining shifts, noise draws and fits. Bonferroni intervals cover four contrasts per receiver (9,999 resamples for the original policies and 19,999 for the cross-side and outer-pair comparisons).

\subsection{Worst-angle coverage versus mean sounding energy}
Both criteria select $\{2,3\}$ on the symmetric sector. On $[-60^\circ,45^\circ]$, maximum mean energy $\mathbb E_\theta[A_S]$ still favors $\{2,3\}$, while minimax selects $\{0,3\}$. Its mean sounding energy is lower (6.511 versus 7.459), yet its worst single-ray variance ratio drops from 1.984 to 1.477. On 2,048 new ten-ray scenes with arrivals uniform on this sector, its median known-angle $\Gamma_S$ is 1.328 versus 1.627. Minimax gives the smaller value in 1,524 scenes (74.4\%). All modes are eligible for data.

Improving gain information changes the beam decisions differently for the two receivers. Minimax raises the solver's DFT rate by 0.0052~bit/s/Hz ($[0.0004,0.0100]$). For CGT with MRC the difference is $-0.0116$ ($[-0.0154,-0.0079]$). The other intervals include zero (19,999 paired scene resamples, 95\% simultaneous over combiners per receiver). An uncertain gain contrast in~\eqref{eq:multi} can perturb the leading beams similarly and preserve their order. All severe losses here occur on the same-side control $\{1,3\}$.

\subsection{Clustered channels and receiver orientation}
\begin{table}[t]\centering\caption{Frequency (\%) of losses above 2~bit/s/Hz on clustered channels with all modes eligible. Within each comparison, the realization, orientation and codebook are shared.}\label{tab:transfer}
\small\setlength{\tabcolsep}{3pt}\renewcommand{\arraystretch}{1.055}
\begin{tabularx}{\columnwidth}{Lrrrr}\toprule
&\multicolumn{2}{c}{\bfseries CGT}&\multicolumn{2}{c}{\bfseries Sparse solver}\\
\cmidrule(lr){2-3}\cmidrule(l){4-5}
\textbf{CDL profile, pose} & $\{2,3\}$ & \textbf{Balanced} & $\{2,3\}$ & \textbf{Balanced}\\\midrule
B, facing & 10.744 & 13.770 & 10.747 & 18.367\\
\rowcolor{focusrow} B, random yaw & 12.591 & 13.839 & 13.279 & 19.135\\
C, facing & 3.189 & 3.383 & 4.396 & 5.591\\
D, facing & 0 & 0 & 0.00521 & 0.00260\\\bottomrule
\end{tabularx}\end{table}
We test 3GPP clustered delay-line (CDL) profiles B, C and D at 6.7~GHz and 100-ns delay spread~\cite{cdl}. Each channel is a single-polarization snapshot at zero baseband frequency. Three-dimensional ray directions determine steering, and local azimuth determines pattern gain. In each profile 100 facing realizations set the power scale to $P_0$ and 400 separate realizations form the test set. Both layouts share two noise draws and 48 masked codebooks. For CDL-B, a further comparison rotates the array and patterns together by a yaw offset uniform on $[-30^\circ,30^\circ]$ per realization, preserving the rays, noise, layouts and power scale.

On facing CDL-B, the inner pair's mean-rate advantage over balanced sounding is 0.144~bit/s/Hz for CGT ($[0.088,0.198]$) and 0.271 for the solver ($[0.227,0.317]$). Severe losses fall by 3.03 and 7.62 percentage points (Table~\ref{tab:transfer}). Under random yaw, the rate gains are 0.064 ($[0.015,0.113]$) and 0.205 ($[0.160,0.250]$). Risk falls by an estimated 1.25 points for CGT ($[-0.12,2.63]$) and 5.86 for the solver ($[4.58,7.13]$). On facing CDL-C only the solver's risk-reduction interval lies above zero. Severe events are rare on CDL-D. The 95\% intervals use 19,999 scene resamples with fixed codebooks and cover 12 contrasts per receiver for facing profiles and four across receivers for yaw.

The facing geometry explains why the inner pair is well placed on CDL-B. At $180^\circ$ yaw, six clusters with 49.6\% of the tabulated power are centered at local azimuths $6.7^\circ$ and $-24.9^\circ$~\cite[Table~7.7.1-2]{cdl}. At these centers the inner pair supplies 1.50 and 1.23 times the balanced layout's single-ray gain information by~\eqref{eq:coverage}. At the nominal sector edge ($60^\circ$) the ratio falls to 0.50. Cluster spread and yaw shift individual rays across this angular range.

\subsection{Scheduling on the complementary pair}
\begin{figure}[t]
\centering\includegraphics[width=\columnwidth]{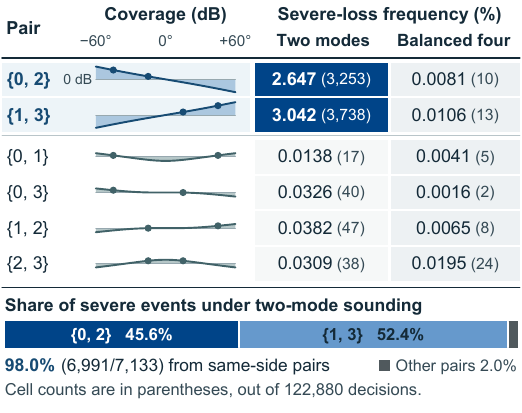}
\caption{Severe-loss frequency with data restricted to the complementary pair at 0-dB sounding and 10-dB data SNR. The oracle is common to both layouts within a row. Curves show $10\log_{10} B_S(\theta)$ on a shared $\pm17$-dB scale. Dots mark sounded boresights. The severe-event counts use 122,880 decisions per cell.}
\label{fig:paired}
\end{figure}
Restricting data transmission to $\mathcal U$ increases the value of spreading the pilots. Balanced sounding measures 16 rows in each eligible mode, while a two-mode packet contains none of those rows. Across 512 further scenes, 48 codebooks and five CGT fits, severe losses occur in 0.9675\% of two-mode decisions and 0.0084\% of balanced decisions (Fig.~\ref{fig:paired}). The same-side pairs produce 6,991 of the 7,133 severe two-mode decisions. Their severe-loss frequency is 2.845\%, compared with 0.0289\% for the cross-side pairs.

On the fixed pair $\{0,3\}$ at 10-dB sounding, CGT exceeds the solver by 0.111 and 0.029~bit/s/Hz on facing CDL-B and C with native DFT beams restricted to $\{1,2\}$. On CDL-D both attain the oracle rate on every decision despite different channel errors.

\subsection{Implementation considerations}
Across 168 clustered-channel packets, one pinned Intel Xeon Platinum 8352M thread (2.30~GHz) took a median 32.45~ms per packet for CGT and 15.71~ms for the sparse solver (batch size one). A separate FP32 CGT benchmark with initialized weights and one GPU-resident packet took a median 9.27~ms on an NVIDIA A100-SXM4. Both timings exclude beam search and switching. Switching delays reduce payload time~\cite{delay}, and layout-dependent coupling would require calibrated embedded patterns.

\section{Conclusion}
After two-mode sounding, the learned receiver and the calibrated sparse solver each recover over four-fifths of the extra mean rate available with perfect CSI on nominal channels. With all data modes eligible, balanced sounding outperforms a random pair for the learned receiver on nominal channels. It also sharply reduces severe losses when data must use the complementary modes. If pilots are concentrated on a pair, sounding across broadside removes most of the excess severe losses with masked beams on nominal channels. The minimax inner pair also raises mean rate over balanced sounding for both receivers on CDL-B under random yaw.

\end{document}